\documentclass[conference]{IEEEtran}
\IEEEoverridecommandlockouts

\usepackage{cite}
\usepackage{amsmath,amssymb,amsfonts}
\usepackage{amsthm}
\theoremstyle{definition}
\usepackage{graphicx}
\usepackage{textcomp}
\usepackage{xcolor}
\usepackage{xspace}
\def\BibTeX{{\rm B\kern-.05em{\sc i\kern-.025em b}\kern-.08em
    T\kern-.1667em\lower.7ex\hbox{E}\kern-.125emX}}

\usepackage[shortlabels]{enumitem}
\usepackage{listings}
\usepackage{courier}
\usepackage{pgfplots}
\usepgfplotslibrary{colorbrewer}
\pgfplotsset{compat = 1.15, cycle list/Set1-8}
\usetikzlibrary{pgfplots.statistics, pgfplots.colorbrewer}
\usepackage{pgfplotstable}
\usepackage{filecontents}
\usepackage{tabularx}
\usepackage{booktabs}
\usepackage{algorithm}
\usepackage{algpseudocode}
\usepackage{multirow}
\usepackage{orcidlink}
\usepackage{hyperref}
\usepackage{fontawesome}
\usepackage{comment}
\hypersetup{hidelinks}
\usepackage{cleveref}
\usepackage{tikz}
\usetikzlibrary{
  arrows.meta,
  positioning,
  calc,
  fit,
  backgrounds,
  shapes.geometric,
  decorations.pathreplacing
}
\definecolor{Ink}{HTML}{243449}
\definecolor{Muted}{HTML}{596779}
\definecolor{Sone}{HTML}{2563A6}
\definecolor{Stwo}{HTML}{BF6B12}
\definecolor{Sthree}{HTML}{187E74}
\definecolor{Alert}{HTML}{B63C43}
\definecolor{srcOne}{RGB}{31,84,147}
\definecolor{srcTwo}{RGB}{212,142,38}
\definecolor{blind}{RGB}{120,120,130}
\definecolor{srcA}{HTML}{2666A2}
\definecolor{srcB}{HTML}{BC751A}
\definecolor{srcC}{HTML}{238477}
\definecolor{ICDark}{HTML}{27364B}
\newcommand{\palette}{3}
\newcommand{\setpalette}[1]{%
  \ifcase#1\relax
  \or 
    \definecolor{srcOther}{HTML}{0072B2}\definecolor{srcOwn}{HTML}{E69F00}\definecolor{ok}{HTML}{009E73}\definecolor{viol}{HTML}{D55E00}\colorlet{srcOwnText}{ICDark}\colorlet{violInk}{viol}
  \or 
    \definecolor{srcOther}{HTML}{4477AA}\definecolor{srcOwn}{HTML}{CCBB44}\definecolor{ok}{HTML}{228833}\definecolor{viol}{HTML}{EE6677}\colorlet{srcOwnText}{ICDark}\colorlet{violInk}{viol}
  \or 
    \definecolor{srcOther}{HTML}{0077BB}\definecolor{srcOwn}{HTML}{EE7733}\definecolor{ok}{HTML}{009988}\definecolor{viol}{HTML}{CC3311}\colorlet{srcOwnText}{white}\colorlet{violInk}{viol}
  \or 
    \definecolor{srcOther}{HTML}{332288}\definecolor{srcOwn}{HTML}{DDCC77}\definecolor{ok}{HTML}{44AA99}\definecolor{viol}{HTML}{882255}\colorlet{srcOwnText}{ICDark}\colorlet{violInk}{viol}
  \or 
    \definecolor{srcOther}{HTML}{004488}\definecolor{srcOwn}{HTML}{DDAA33}\definecolor{ok}{HTML}{6699CC}\definecolor{viol}{HTML}{BB5566}\colorlet{srcOwnText}{ICDark}\colorlet{violInk}{viol}
  \or 
    \definecolor{srcOther}{HTML}{377EB8}\definecolor{srcOwn}{HTML}{984EA3}\definecolor{ok}{HTML}{4DAF4A}\definecolor{viol}{HTML}{E41A1C}\colorlet{srcOwnText}{white}\colorlet{violInk}{viol}
  \or 
    \definecolor{srcOther}{HTML}{7570B3}\definecolor{srcOwn}{HTML}{D95F02}\definecolor{ok}{HTML}{1B9E77}\definecolor{viol}{HTML}{E7298A}\colorlet{srcOwnText}{white}\colorlet{violInk}{viol}
  \or 
    \definecolor{srcOther}{HTML}{8DA0CB}\definecolor{srcOwn}{HTML}{FC8D62}\definecolor{ok}{HTML}{66C2A5}\definecolor{viol}{HTML}{E78AC3}\colorlet{srcOwnText}{ICDark}\colorlet{violInk}{viol}
  \or 
    \definecolor{srcOther}{HTML}{4E79A7}\definecolor{srcOwn}{HTML}{F28E2B}\definecolor{ok}{HTML}{59A14F}\definecolor{viol}{HTML}{E15759}\colorlet{srcOwnText}{ICDark}\colorlet{violInk}{viol}
  \or 
    \definecolor{srcOther}{HTML}{5778A4}\definecolor{srcOwn}{HTML}{E49444}\definecolor{ok}{HTML}{85B6B2}\definecolor{viol}{HTML}{D1615D}\colorlet{srcOwnText}{ICDark}\colorlet{violInk}{viol}
  \or 
    \definecolor{srcOther}{HTML}{648FFF}\definecolor{srcOwn}{HTML}{785EF0}\definecolor{ok}{HTML}{FFB000}\definecolor{viol}{HTML}{DC267F}\colorlet{srcOwnText}{white}\colorlet{violInk}{viol}
  \or 
    \definecolor{srcOther}{HTML}{5E81AC}\definecolor{srcOwn}{HTML}{B48EAD}\definecolor{ok}{HTML}{A3BE8C}\definecolor{viol}{HTML}{BF616A}\colorlet{srcOwnText}{white}\colorlet{violInk}{viol}
  \or 
    \definecolor{srcOther}{HTML}{268BD2}\definecolor{srcOwn}{HTML}{6C71C4}\definecolor{ok}{HTML}{2AA198}\definecolor{viol}{HTML}{DC322F}\colorlet{srcOwnText}{white}\colorlet{violInk}{viol}
  \or 
    \definecolor{srcOther}{HTML}{006BA2}\definecolor{srcOwn}{HTML}{3EBCD2}\definecolor{ok}{HTML}{379A8B}\definecolor{viol}{HTML}{DB444B}\colorlet{srcOwnText}{ICDark}\colorlet{violInk}{viol}
  \or 
    \definecolor{srcOther}{HTML}{0F5499}\definecolor{srcOwn}{HTML}{990F3D}\definecolor{ok}{HTML}{593380}\definecolor{viol}{HTML}{FF7FAA}\colorlet{srcOwnText}{white}\colorlet{violInk}{viol}
  \or 
    \definecolor{srcOther}{HTML}{3C5488}\definecolor{srcOwn}{HTML}{4DBBD5}\definecolor{ok}{HTML}{00A087}\definecolor{viol}{HTML}{E64B35}\colorlet{srcOwnText}{ICDark}\colorlet{violInk}{viol}
  \or 
    \definecolor{srcOther}{HTML}{00468B}\definecolor{srcOwn}{HTML}{42B540}\definecolor{ok}{HTML}{0099B4}\definecolor{viol}{HTML}{ED0000}\colorlet{srcOwnText}{white}\colorlet{violInk}{viol}
  \or 
    \definecolor{srcOther}{HTML}{0072B5}\definecolor{srcOwn}{HTML}{E18727}\definecolor{ok}{HTML}{20854E}\definecolor{viol}{HTML}{BC3C29}\colorlet{srcOwnText}{white}\colorlet{violInk}{viol}
  \or 
    \definecolor{srcOther}{HTML}{374E55}\definecolor{srcOwn}{HTML}{DF8F44}\definecolor{ok}{HTML}{00A1D5}\definecolor{viol}{HTML}{B24745}\colorlet{srcOwnText}{ICDark}\colorlet{violInk}{viol}
  \or 
    \definecolor{srcOther}{HTML}{3B4992}\definecolor{srcOwn}{HTML}{008B45}\definecolor{ok}{HTML}{631879}\definecolor{viol}{HTML}{EE0000}\colorlet{srcOwnText}{white}\colorlet{violInk}{viol}
  \or 
    \definecolor{srcOther}{HTML}{440154}\definecolor{srcOwn}{HTML}{31688E}\definecolor{ok}{HTML}{35B779}\definecolor{viol}{HTML}{FDE725}\colorlet{srcOwnText}{white}\colorlet{violInk}{viol!70!black}
  \or 
    \definecolor{srcOther}{HTML}{00204D}\definecolor{srcOwn}{HTML}{575C6D}\definecolor{ok}{HTML}{A69D75}\definecolor{viol}{HTML}{FFEA46}\colorlet{srcOwnText}{white}\colorlet{violInk}{viol!70!black}
  \or 
    \definecolor{srcOther}{HTML}{0D0887}\definecolor{srcOwn}{HTML}{9C179E}\definecolor{ok}{HTML}{ED7953}\definecolor{viol}{HTML}{F0F921}\colorlet{srcOwnText}{white}\colorlet{violInk}{viol!70!black}
  \or 
    \definecolor{srcOther}{HTML}{4A6C6F}\definecolor{srcOwn}{HTML}{846075}\definecolor{ok}{HTML}{AF9AB2}\definecolor{viol}{HTML}{C4573A}\colorlet{srcOwnText}{white}\colorlet{violInk}{viol}
  \or 
    \definecolor{srcOther}{HTML}{03045E}\definecolor{srcOwn}{HTML}{0077B6}\definecolor{ok}{HTML}{90E0EF}\definecolor{viol}{HTML}{E76F51}\colorlet{srcOwnText}{white}\colorlet{violInk}{viol}
  \or 
    \definecolor{srcOther}{HTML}{2D6A4F}\definecolor{srcOwn}{HTML}{52B788}\definecolor{ok}{HTML}{B7E4C7}\definecolor{viol}{HTML}{9D0208}\colorlet{srcOwnText}{ICDark}\colorlet{violInk}{viol}
  \or 
    \definecolor{srcOther}{HTML}{334155}\definecolor{srcOwn}{HTML}{64748B}\definecolor{ok}{HTML}{94A3B8}\definecolor{viol}{HTML}{F97316}\colorlet{srcOwnText}{white}\colorlet{violInk}{viol}
  \or 
    \definecolor{srcOther}{HTML}{3730A3}\definecolor{srcOwn}{HTML}{818CF8}\definecolor{ok}{HTML}{C7D2FE}\definecolor{viol}{HTML}{D97706}\colorlet{srcOwnText}{white}\colorlet{violInk}{viol}
  \or 
    \definecolor{srcOther}{HTML}{0F766E}\definecolor{srcOwn}{HTML}{5EEAD4}\definecolor{ok}{HTML}{99F6E4}\definecolor{viol}{HTML}{E11D48}\colorlet{srcOwnText}{ICDark}\colorlet{violInk}{viol}
  \or 
    \definecolor{srcOther}{HTML}{A0C4FF}\definecolor{srcOwn}{HTML}{BDB2FF}\definecolor{ok}{HTML}{CAFFBF}\definecolor{viol}{HTML}{FFADAD}\colorlet{srcOwnText}{ICDark}\colorlet{violInk}{viol!70!black}
  \or 
    \definecolor{srcOther}{HTML}{2F5D8A}\definecolor{srcOwn}{HTML}{8DB8D8}\definecolor{ok}{HTML}{2A9D8F}\definecolor{viol}{HTML}{D1495B}\colorlet{srcOwnText}{ICDark}\colorlet{violInk}{viol}
  \or 
    \definecolor{srcOther}{HTML}{243F73}\definecolor{srcOwn}{HTML}{6F95C9}\definecolor{ok}{HTML}{4A9C82}\definecolor{viol}{HTML}{E07A3F}\colorlet{srcOwnText}{white}\colorlet{violInk}{viol!85!black}
  \or 
    \definecolor{srcOther}{HTML}{3A4D6B}\definecolor{srcOwn}{HTML}{9AAAC4}\definecolor{ok}{HTML}{5B9A8B}\definecolor{viol}{HTML}{B5485C}\colorlet{srcOwnText}{ICDark}\colorlet{violInk}{viol}
  \fi
  \colorlet{okInk}{ok!80!black}}
\setpalette{\palette}

\makeatletter
\newcommand{\steplabel}[2]{\phantomsection\def\@currentlabel{#1}\label{#2}}
\makeatother

\newif\ifarxiv
\arxivtrue        

\newcommand{\arxivonly}[1]{\ifarxiv#1\fi}

\newcommand{\approach}{\textsc{CAUSA}\xspace}
\newtheorem{definition}{Definition}

\newtheorem{proposition}{Proposition}

\begin{document}

\title{
\approach: Tracing Uncertainty Requirements to Source Revisions in Multi-Model Architectures
\arxivonly{\thanks{Accepted at the 24th IEEE International Conference on Software Architecture (ICSA 2027). This is the authors' preprint, the final version will appear in the ICSA 2027 proceedings. \textcopyright\ 2027 IEEE. Personal use of this material is permitted. Permission from IEEE must be obtained for all other uses, in any current or future media, including reprinting/republishing this material for advertising or promotional purposes, creating new collective works, for resale or redistribution to servers or lists, or reuse of any copyrighted component of this work in other works.}}
\thanks{Funded by the Deutsche Forschungsgemeinschaft (DFG, German Research Foundation) – SFB 1608 – 501798263.}
}

\author{\IEEEauthorblockN{Johannes Mäkelburg}
\IEEEauthorblockA{
\textit{Technical University of Munich}\\
Munich, Germany \\
johannes.makelburg@tum.de\orcidlink{0009-0001-3821-7817}}
\and
\IEEEauthorblockN{Maribel Acosta}
\IEEEauthorblockA{\textit{Technical University of Munich}\\
Munich, Germany \\
maribel.acosta@tum.de\orcidlink{0000-0002-1209-2868}}
}

\maketitle

\begin{abstract}
Multi-model architectures describe a system through related models owned by different teams, and uncertainty in component properties propagates across their relations into quantities that one model derives from values in others.
When this uncertainty exceeds what a requirement allows, conformance checking detects the violation, and impact analysis identifies the sources that reach it, but neither tells the architect which team must reduce which uncertainty, by how much, or whether any permitted change suffices.
We present \approach, in which teams declare uncertainty requirements that limit how much an architectural quantity may vary.
\approach audits these requirements for contradictions and redundancy, traces each violation across models to the sources and relation paths that cause it, quantifies each source's contribution, and decides whether permitted revisions of source uncertainty can meet the requirement.
To this end, \approach propagates source uncertainty as sets that keep each source identifiable, and computes contributions and least revisions via linear programs whose verdicts are verified in exact arithmetic.
Its predictions are exact along affine paths of the declared model, whereas revisions across nonlinear relations are confirmed by renewed propagation.
We evaluate \approach on six AADL systems with requirements written by their authors, two exemplars, eleven cyber-physical systems we modeled from public data, and 74 Modelica library systems.
The audit detects all injected defects, and the source with the largest contribution often lies in another model than the constrained quantity.
On these eleven cyber-physical systems and the AADL rules, fewer sources suffice than impact analysis reports, and 18 groups of library rules are certified as unattainable within the assigned tolerance classes.
\end{abstract}


\section{Introduction}
\label{sec:intro}

Software architectures are described by several models, each addressing one concern such as component structure, deployment, performance, and other aspects of the same system~\cite{kruchten1995architecture,bruneliere2019feature}.
Explicit relations between these models make their dependencies available for analysis and consistency management~\cite{bhave2011view,klare2021enabling}.
The models also contain uncertain information: component properties are estimated from incomplete evidence, and operating conditions and service times vary~\cite{celiku2007augmenting,trubiani2013model}.
Relations carry this uncertainty from one model into derived quantities of others~\cite{acosta2022uncertainty}, and it affects the decisions drawn from them~\cite{esfahani2013guidearch}.

Consider the checkout service of an online shop, in which a gateway forwards each request to an authentication service and to a database that replicates its writes.
Its end-to-end latency is assessed in a performance model, but it depends on service times declared in component and deployment models owned by other teams.
In addition to an objective on latency itself, the architects require that its uncertainty, the spread of latencies the models admit, whether from uncertain estimates or varying service times, remain within $5\,\mathrm{ms}$, much as quality-of-service objectives bound delay variation separately from delay~\cite{itu2011y1541}.
The latency uncertainty is $8\,\mathrm{ms}$, so the requirement is violated.
The architects now need to know which team must reduce which uncertainty, by how much, and whether any change the teams are permitted to make can meet the requirement at all.
None of the models answers this alone.
The database query time reaches the latency directly and again through the replica write in the deployment model, so its full contribution, and the effect of revising it, follow only from both paths together.

Existing approaches answer parts of these questions.
Consistency management detects violations~\cite{klare2021enabling}, and architectural uncertainty analysis compares design alternatives~\cite{trubiani2013model,esfahani2013guidearch,perez2026architectural,weyns2025architectural}, while uncertainty impact analysis identifies the sources that reach a violated property~\cite{hahner2023architecture,camara2024uncertainty}.
None of them quantifies how much each source contributes or decides whether the changes the teams may make can meet the requirement.

We present \approach (Characterize, Audit, Unfold, Score, Adjust), which traces uncertainty requirements to source revisions in multi-model architectures whose relations are acyclic and affine or locally linearized, for independent sources and for sources coupled by declared constraints.
Teams declare \emph{uncertainty requirements}, bounds on the uncertainty of architectural quantities, which \approach audits for contradictions and redundancy.
It propagates the source uncertainties across the models with set-based methods, keeps each source identifiable, and attributes a violation to the sources and relation paths that cause it.
It then optimizes revisions of the source specifications within what each team may change, states when this optimum holds for the declared architecture, and confirms revisions across nonlinear relations by renewed propagation.
In the example, \approach identifies query time as the largest contributor and proposes to reduce its uncertainty by half, which the architect forwards to the database team as a target.

We evaluate \approach on subjects ranging from architecture exemplars and AADL systems with requirements written by their authors, modeled cyber-physical systems, and Modelica libraries.
The audit finds every injected rule defect, and the propagated sets match an independent oracle along affine paths and enclose all samples across nonlinear relations.
Revising the source with the largest contribution is the best single revision on almost every violated rule, and a median of 1 to 3.5 sources suffices where impact analysis names 2 to 6.
On the modeled systems and AADL rules, the least revisions reduce the sources about half as much as scaling all of them uniformly, and across nonlinear relations they come within $4\%$ of a branch-and-bound search.

Our contributions are:
\begin{enumerate}[C1,leftmargin=*]
\item \emph{Uncertainty requirements} stated as rules, with an audit for malformed, contradictory, and redundant rules (Secs.~\ref{sec:declare}--\ref{sec:check}).
\item \emph{Source-preserving tracing and attribution} of violations to sources across models (Secs.~\ref{sec:propagate}--\ref{sec:assess}).
\item \emph{Certified realizability} of propagated-radius and value-bound rules under permitted source revisions in the declared model, with revision proposals that are exact along affine paths (Sec.~\ref{sec:attribute}).
\item \emph{An evaluation} on external architecture and engineering models, systems modeled from public data, and fixtures (Sec.~\ref{sec:eval}).
\end{enumerate}

\section{Running Example}
\label{sec:example}

\begin{figure}[t]
\centering
\resizebox{0.8\columnwidth}{!}{\begin{tikzpicture}[
  font=\small,
  text=ICDark,
  card/.style={draw=ICDark!22, fill=ICDark!2, rounded corners=5pt, line width=.5pt},
  model/.style={card, align=center, minimum width=2.65cm, minimum height=1.10cm, inner sep=6pt},
  source/.style={circle, draw=none, text=white, minimum size=4.8mm, inner sep=0pt, font=\scriptsize},
  scoped/.style={model, draw=ICDark, line width=1.1pt, minimum width=3.55cm},
  relation/.style={-{Stealth[length=1.5mm,width=1.1mm]}, draw=ICDark!65, line width=.65pt},
  qpath/.style={relation, draw=srcOther, line width=1.1pt},
  condition/.style={model, draw=ICDark!60, fill=ICDark!4, line width=.6pt, minimum width=2.45cm},
  labeltext/.style={font=\scriptsize}
]
\begin{scope}[on background layer]
  \draw[card] (-1.45,-.70) rectangle (7.15,1.15);
\end{scope}
\node[font=\small\bfseries] at (2.85,.80) {Component model};
\node[labeltext] at (0,.30) {Database query};
\node[labeltext] at (2.85,.30) {Authentication};
\node[labeltext] at (5.70,.30) {Gateway};
\node[source,fill=srcOther] (db) at (0,-.22) {$q$};
\node[source,fill=srcOther!75] (auth) at (2.85,-.22) {$u$};
\node[source,fill=srcOther!55] (gw) at (5.70,-.22) {$n$};
\node[model] (repl) at (0,-2.05)
  {\textbf{Deployment model}\\[3pt] {\scriptsize Replica write $\delta=\kappa\,q$}};
\node[scoped] (lat) at (2.85,-3.75)
  {\textbf{Performance model}\\[3pt]
   {\scriptsize Latency $T=n+2u+q+\delta$}\\[2pt]
   {\textbf{\scriptsize objective $T\leq 47\,$ms}}};
\node[condition] (rule) at (6.65,-3.75)
  {\textbf{Requirement}\\[3pt]
   {\scriptsize uncertainty arriving at $T$}\\[2pt]
   {\textbf{\scriptsize $r_T\leq 5\,$ms}}};
\draw[qpath] (db.south) -- node[labeltext, right, text=srcOther] {$\kappa$} (repl.north);
\draw[qpath,rounded corners=5pt] (repl.south) -- (0,-3.75) -- (lat.west);
\draw[qpath,rounded corners=5pt] (db.south east) -- (1.65,-1.15) -- node[labeltext, right, text=srcOther, pos=.5] {$1$} (1.65,-2.65) -- ($(lat.north)+(-.65,0)$);
\draw[relation] (auth.south) -- node[labeltext, right, pos=.45] {$2$} (lat.north);
\draw[relation] (gw.south) -- node[labeltext, right, pos=.45] {$1$} ($(lat.north)+(1.05,0)$);
\draw[draw=ICDark!65, densely dotted, line width=.65pt] (lat.east) -- (rule.west);
\end{tikzpicture}}
\caption{Running example. Query time $q$ reaches latency $T$ directly and through the replica write (highlighted, with transfers $1$ and $\kappa$). The uncertainty requirement bounds the uncertainty propagated to $T$.}
\label{fig:running}
\end{figure}
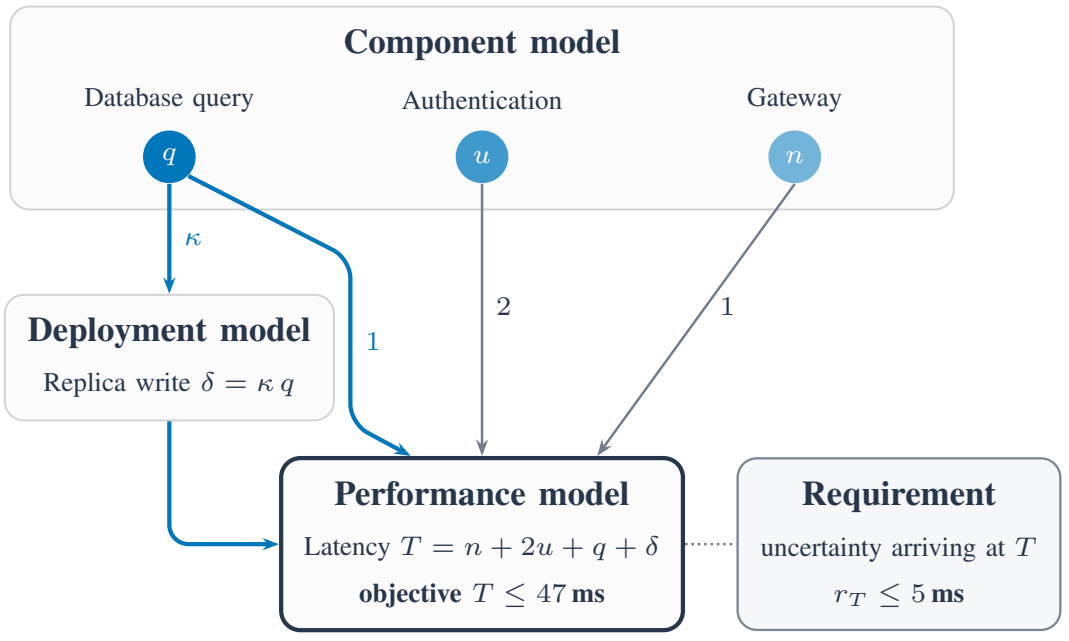

Fig.~\ref{fig:running} shows the checkout service of the online shop, described by three related models.
A component model records the service times of a database query $q$, authentication $u$, and a gateway $n$, the deployment model derives the time $\delta=\kappa q$ for a synchronous replica write, and the performance model computes the latency $T=n+2u+q+\delta$ of a request that authenticates the user twice, each model owned by a different team.

An architect declares two requirements with different purposes.
The latency objective $T\le47\,\mathrm{ms}$ specifies acceptable response times, and the uncertainty requirement states that the uncertainty at $T$, measured as half the range of possible latencies, be at most $5\,\mathrm{ms}$.

Suppose $q\in[16,24]\,\mathrm{ms}$, $u\in[5.25,6.75]\,\mathrm{ms}$, $n\in[5.5,6.5]\,\mathrm{ms}$, and $\kappa=0.5$.
With independent sources, the models permit $T\in[40,56]\,\mathrm{ms}$, whose radius is $8\,\mathrm{ms}$.
Restricting attention to the latencies admitted by the objective leaves $[40,47]\,\mathrm{ms}$, half of whose range is $3.5\,\mathrm{ms}$, although the nominal latency of $48\,\mathrm{ms}$ itself exceeds the objective.
Thus, the uncertainty propagated from the components violates the $5\,\mathrm{ms}$ bound, even though the uncertainty within the objective satisfies it, and the architect must decide which team to ask for a tighter specification.

\section{Preliminaries}
\label{sec:prelim}

\paragraph{Multi-model architectures}
An architecture is described by models $\mathcal M=\{M_1,\ldots,M_n\}$ that address complementary concerns~\cite{iso2022iso}.
Their elements form the set $\mathcal E$, and each element $e$ carries a value $x_e$.
We consider scalar-valued elements, with one element per coordinate of a vector-valued quantity and a derived element for a requirement on a combination of quantities.

Consistency relations $\mathcal R$ connect values across models~\cite{klare2021enabling}.
An affine relation $R\in\mathcal R$ determines a target $v$ from arguments $y_1,\ldots,y_m$ as $x_v=\beta_R+\sum_j M_{R,j}x_{y_j}$, with offset $\beta_R$ and transfer coefficients $M_{R,j}$.
The relations form the \emph{dependency graph}, with an edge from each argument to its target.
\paragraph{Constrained zonotopes}
We represent uncertainty as sets of possible values.
A box of intervals, one per quantity, loses how quantities depend on each other, for example, that the replica write and the latency both vary with the query time.
Constrained zonotopes preserve such dependencies via shared factors and can also express explicit couplings between sources, such as two service times that cannot both be at their maximum.
A constrained zonotope~\cite{scott2016constrained} is
\begin{equation}
Z=\{c+G\xi\mid A\xi=b,\ \|\xi\|_\infty\le1\},
\label{eq:cz}
\end{equation}
where $c$ is the center, $G$ contains the generator coefficients, and the bounded factors $\xi$ describe variation.
The constraints $A\xi=b$ restrict which factor combinations are possible.
Affine maps transform $c$ and $G$ while retaining these constraints.

\begin{figure*}[t!]
  \centering
  \resizebox{.9\textwidth}{!}{\input{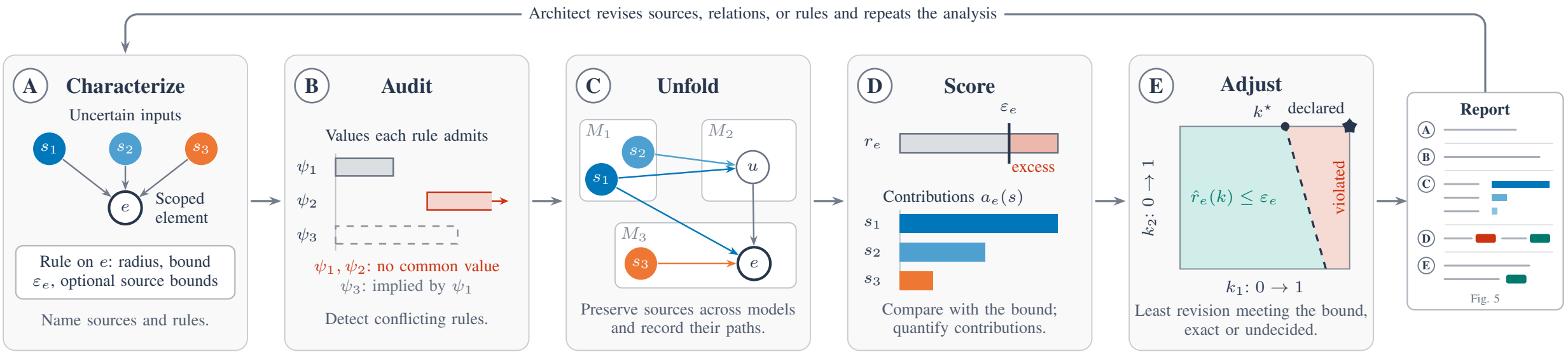}}
  \caption{Overview of \approach. (A) Characterize sources, scoped elements, and rules. (B) Audit the rule set. (C) Unfold uncertainty across models, preserving source identities, and record the paths. (D) Score propagated uncertainty against the bound and attribute it to sources. (E) Adjust: revisions $(k_1,k_2)$ that meet the bound, with $\star$ as declared and $\bullet$ the least total reduction. Bar lengths are illustrative.}
  \label{fig:approach-overview}
\end{figure*}

\section{The \approach Approach}
\label{sec:approach}

\approach supports an architect from declaring uncertainty requirements to revising the source specifications that violate them.
Given the related models with their relations, source uncertainties, the rules, and the permitted reductions, \approach outputs a report that collects the results of its five steps (Fig.~\ref{fig:approach-overview}).
Each step answers one question that a violated uncertainty requirement raises: where uncertainty enters and what is required (Sec.~\ref{sec:declare}), whether the requirements are consistent (Sec.~\ref{sec:check}), which values each element can take (Sec.~\ref{sec:propagate}), which rules are violated and by which sources (Sec.~\ref{sec:assess}), and which sources to revise (Sec.~\ref{sec:attribute}).
The architect forwards each team its revision target, or revises relations or rules, and repeats the analysis.

\subsection{Characterizing Sources and Requirements}
\label{sec:declare}

The first question is where uncertainty enters the architecture and where it must stay within bounds.
Uncertainty enters at the \emph{sources} $\mathcal S\subseteq\mathcal E$, the root elements of the dependency graph.
Each source $s$ specifies its possible values as a constrained zonotope $Z_s$ (Eq.~\eqref{eq:cz}), such as a tolerance interval, a measured range, or a confidence region of a distribution.
For a confidence region, the propagated sets inherit its confidence level.
In the checkout example (Sec.~\ref{sec:example}), uncertainty enters at the three service times and must stay within $5\,\mathrm{ms}$ at the latency.
Responsibility follows model ownership: whoever owns the model containing an element declares its rules and local value limits and, if it is a source, its uncertainty specification.

A requirement concerns a \emph{scoped element} $e$ and measures its uncertainty by the \emph{radius} of its possible values, half the width $(\overline{x}_e-\underline{x}_e)/2$ of their range from $\underline{x}_e$ to $\overline{x}_e$.
The following two radii matter:
The \emph{propagated radius} $r_e$ covers every value the sources and relations propagate to $e$.
The \emph{consistent radius} $\rho_e$ covers only the values that also satisfy the local value limits declared at $e$, such as a latency objective.
Both radii follow from propagating the source sets through the relations.
In checkout, the latency can take any value in $[40,56]\,\mathrm{ms}$, so $r_T=8\,\mathrm{ms}$, whereas the objective $T\le47\,\mathrm{ms}$ keeps $[40,47]\,\mathrm{ms}$, so $\rho_T=3.5\,\mathrm{ms}$.
A bound on $r_e$ suits a quantity whose variation matters in itself, such as jitter, whereas a bound on $\rho_e$ suits one whose values outside the limit are rejected, for example by a timeout.
The \emph{contribution} $a_e(s)$ is the part of $r_e$ due to source $s$, in checkout $6$, $1.5$, and $0.5\,\mathrm{ms}$ for $q$, $u$, and $n$, respectively.
Table~\ref{tab:conditions} lists the conditions a rule can impose on these quantities.
\begin{table}[t]
\caption{Conditions available in rules, $\varepsilon\ge0$, $\nu\in\mathbb R$, and $S\subseteq\mathcal S$.}
\label{tab:conditions}
\centering
\small
\setlength{\tabcolsep}{4pt}
\renewcommand{\arraystretch}{1.0}
\begin{tabularx}{\columnwidth}{@{}p{0.3\columnwidth}p{0.28\columnwidth}X@{}}
\toprule
\textbf{Requirement} & \textbf{Condition} & \textbf{Holds when}\\
\midrule
Bound, value & $\mathit{val}_{\mathrm{hi}}(\nu)$ & $\overline{x}_e\le \nu$\\
Bound, propagated & $\mathit{rad}_{\mathrm{prop}}(\varepsilon)$ & $r_e\le\varepsilon$\\
Bound, consistent & $\mathit{rad}_{\mathrm{con}}(\varepsilon)$ & $\rho_e\le\varepsilon$\\
Nonzero, propagated & $\mathit{nondeg}_{\mathrm{prop}}$ & $r_e>0$\\
Nonzero, consistent & $\mathit{nondeg}_{\mathrm{con}}$ & $\rho_e>0$\\
Bound, source & $\mathit{src}_S(\varepsilon)$ & $a_e(s)\le\varepsilon$, for all $s\in S$\\
\bottomrule
\end{tabularx}
\end{table}

\begin{definition}[Rule]
\label{def:rule}
A rule $\psi=(e,\varphi)$ states an uncertainty requirement on a scoped element $e$ as a condition $\varphi$ formed from the conditions in Table~\ref{tab:conditions} using conjunction and disjunction.
\end{definition}

Rules are optional, i.e., an element without rules is still propagated and scored, but nothing is required of it.
As in requirement languages and contracts that combine atomic predicates by Boolean connectives~\cite{whittle2009relax,benveniste2012contracts}, a rule combines its conditions freely, and since all radius and contribution conditions are linear, the audit in Sec.~\ref{sec:check} can decide them exactly.
The conditions concern sets of possible values, not a nominal value.
Hence, a bound of zero admits a single value, which the nonzero conditions exclude.
If a quantity cannot be computed, such as $\rho_e$ when no propagated value meets the limits, it is undefined.
Rules that refer to it never hold, even in one disjunct.
Malformed rules, whose target or source condition names an element outside $\mathcal E$ or $\mathcal S$, never hold either.

In checkout, the rule $(T,\mathit{rad}_{\mathrm{prop}}(5\,\mathrm{ms}))$ is violated, whereas $(T,\mathit{rad}_{\mathrm{con}}(5\,\mathrm{ms}))$ would hold.
The objective $T\le47\,\mathrm{ms}$ acts as a local value limit, whereas $\mathit{val}_{\mathrm{hi}}(47\,\mathrm{ms})$ would require every propagated latency to stay below it.

\subsection{Auditing the Rule Set}
\label{sec:check}

The second question is whether the declared rules make sense together.
Several teams can declare rules on the same element, and two declarations can contradict each other or repeat one another.
Before propagation, \approach checks the declared rule set $\Psi$ for such contradictions and redundancies.

The audit uses three invariants that hold whenever the quantities involved are defined.
The consistent radius cannot exceed the propagated radius, since local value limits only remove values.
A source from which no chain of relations leads to $e$ contributes zero, and whether such a chain exists follows from the relations $\mathcal{R}$ alone.
A propagated radius cannot exceed the sum of the source contributions and the remainder $a_e(\lambda)\ge0$ of nonlinear relations, which is zero when no nonlinear relation reaches $e$.
The audit treats $r_e$, $\rho_e$, and the contributions as unknowns.
Values that obey these invariants, $0\le\rho_e\le r_e\le\sum_{s}a_e(s)+a_e(\lambda)$ with $a_e(s)\ge0$, are \emph{feasible}.
\begin{definition}[Rule defects]
\label{def:defects}
The rules $\Psi_e$ on $e$ are \emph{contradictory} if no feasible values satisfy all of them.
A rule in $\Psi_e$ is \emph{redundant} if all feasible values that satisfy the other rules also satisfy it, and \emph{vacuous} if all feasible values satisfy it, such as a bound on a source that does not reach $e$.
\end{definition}
For example, a propagated-radius bound of $10\,\mathrm{ms}$ at $T$ is implied by the existing $5\,\mathrm{ms}$ requirement, while a zero bound contradicts a nonzero condition on the same radius.

The conditions are linear inequalities over the radii and contributions, combined by conjunction and disjunction.
\approach therefore splits the rules into their disjuncts and decides for each, by one linear program, whether its conditions can hold together.
For strict inequalities, such as the nonzero conditions, the program maximizes the smallest margin by which they hold, and they can hold together if this margin is positive.
\approach reports the rules involved only when the solver's certificate verifies in exact arithmetic.
Otherwise, the query is undecided.
Contradictions remain valid when a quantity is undefined, since a rule on an undefined quantity never holds.
Redundancies are confirmed after propagation, once all quantities they use are known to be defined.
Value bounds lie outside the audit, which concerns radii and contributions, and are evaluated when scoring and adjusting.
Defects that arise only through relations between elements lie outside this audit.

\subsection{Unfolding Uncertainty Across Models}
\label{sec:propagate}

\begin{figure}[t]
\centering
\resizebox{0.9\columnwidth}{!}{
\begin{tikzpicture}[font=\scriptsize, text=ICDark, x=1mm, y=1mm,
  tr/.style={-{Stealth[length=1.4mm,width=1mm]}, draw=ICDark!75, line width=.6pt},
  m/.style={font=\scriptsize, fill=white, inner sep=.6pt},
  nm/.style={anchor=south west, inner sep=0pt},
  mdl/.style={anchor=north west, inner sep=0pt, font=\scriptsize\itshape, text=ICDark!75},
  note/.style={anchor=north west, inner sep=0pt, font=\scriptsize}]
\colorlet{cq}{srcOther}\colorlet{cu}{srcOther!60}\colorlet{cn}{srcOther!45}
\newcommand{\card}[8]{%
  \node[nm] at (#1,#2+5.2) {$#3$: $c=#4$};
  \foreach \v/\col/\tc [count=\i from 0] in {#5/cq/white,#6/cu/ICDark,#7/cn/ICDark}{
    \ifdim \v pt=0pt
      \draw[ICDark!55, fill=white] (#1+\i*5.4,#2) rectangle ++(5.2,4.4);
      \node[text=ICDark!65] at (#1+\i*5.4+2.6,#2+2.2) {0};
    \else
      \fill[\col] (#1+\i*5.4,#2) rectangle ++(5.2,4.4);
      \node[text=\tc] at (#1+\i*5.4+2.6,#2+2.2) {\v};
    \fi}
  \node[mdl] at (#1,#2-.8) {#8};}
\node[text=ICDark, anchor=east] at (-1,31.4) {$G$:};
\foreach \t [count=\i from 0] in {\xi_q,\xi_u,\xi_n} \node[text=ICDark] at (\i*5.4+2.6,31.4) {$\t$};
\card{0}{22}{n}{6}{0}{0}{0.5}{component model}
\card{0}{11}{u}{6}{0}{0.75}{0}{component model}
\card{0}{0}{q}{20}{4}{0}{0}{component model}
\card{29}{0}{\delta}{10}{2}{0}{0}{deployment model}
\node[note, text=cq] at (29,-4.6) {$=\kappa\,(c_q,G_q)$};
\card{57}{11}{T}{48}{6}{1.5}{0.5}{performance model}
\node[note, text=cq] at (57,6.6) {$6=(1{+}\kappa)\,4$};
\node[note] at (57,2.8) {$D_T=48\pm\|G_T\|_1$};
\node[note] at (57,-1.0) {$\phantom{D_T}=[40,56]$};
\draw[tr, draw=cq, line width=1pt] (17,2.2) -- node[m,above=.5pt] {$M=\kappa$} (28,2.2);
\draw[tr, draw=cq, line width=1pt] (46,3.5) -- node[m,pos=.5,left=1.5pt] {$M=1$} (56.5,12.0);
\draw[tr, draw=cq, line width=1pt] (17,4.4) -- node[m,pos=.6,above=.5pt] {$M=1$} (56.5,13.0);
\draw[tr] (17,13.2) -- node[m,pos=.25] {$M=2$} (56.5,14.0);
\draw[tr] (17,24.2) -- node[m,pos=.25] {$M=1$} (56.5,15.0);
\end{tikzpicture}}
\caption{Propagation in checkout. Each element is a center $c$ and one generator column per source factor. A relation adds the columns of its arguments weighted by its coefficients $M$, so both paths of the query time add in the $\xi_q$ column of $G_T$.}
\label{fig:unfold}
\end{figure}
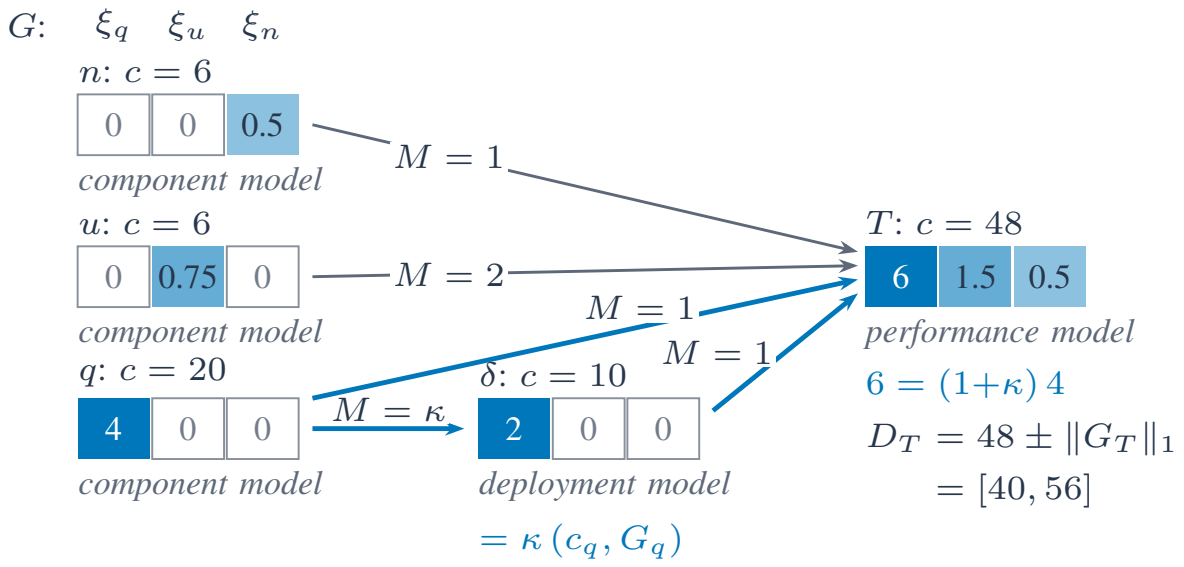

The third question is which values each element can take and through which paths the sources reach it.
For checkout, the latency can take any value in $[40,56]\,\mathrm{ms}$, and the query time reaches it along two paths.
Each source varies through its own factors, and a relation combines the centers and generators of its arguments with its coefficients, so every element ends up as a combination of the source factors.
\begin{definition}[Propagation]
\label{def:prop}
All elements are written over one factor vector $\xi$, in which each source owns its own factors.
Each element $e$ has a center $c_e$ and a generator matrix $G_e$ with one column per source factor, computed in the order of the dependency graph.
If $e$ is a source, they are those of its set $Z_e$, placed in the columns $e$ owns, with zeros elsewhere.
If $e$ is the target of an affine relation $R$ with arguments $y_1,\ldots,y_m$, they are
\begin{equation}
c_e=\beta_R+\sum_j M_{R,j}c_{y_j},
\qquad
G_e=\sum_j M_{R,j}G_{y_j}.
\label{eq:step}
\end{equation}
The \emph{propagated set} of $e$
\begin{equation}
D_e=\{c_e+G_e\xi\mid\xi\in\Xi_e\},
\label{eq:propagated}
\end{equation}
a constrained zonotope (Eq.~\eqref{eq:cz}) whose factor set $\Xi_e$ contains the $\xi$ with $\|\xi\|_\infty\le1$ that satisfy the constraints declared by the sources reaching $e$, and whose radius is the propagated radius $r_e$.
\end{definition}
For checkout, the query time $q\in[16,24]\,\mathrm{ms}$ has $c_q=20$ and $G_q=(4,0,0)$ on the factors $(\xi_q,\xi_u,\xi_n)$, the relation $\delta=\kappa q$ gives $c_\delta=10$ and $G_\delta=(2,0,0)$, and $T=n+2u+q+\delta$ gives $c_T=48$ and $G_T=(6,1.5,0.5)$, so $D_T=[40,56]\,\mathrm{ms}$ (Fig.~\ref{fig:unfold}).
If every relation that determines $e$ or one of its ancestors is affine, the propagated set is exact: $D_e$ equals the set of values of $x_e$ that the sources, their constraints, and these relations jointly admit, since affine maps are exact operations on constrained zonotopes~\cite{scott2016constrained}.
Feedback between models, such as service times that depend on load, makes the graph cyclic and is out of scope, so \approach rejects it.

For a nonlinear relation, a first-order Taylor model~\cite{althoff2016cora}, or secant slopes for a minimum or maximum, supplies center and generators, and additional bounded factors, denoted collectively by $\lambda$, enclose its remainder, so $D_e$ contains every value admitted by the sources and relations but can be wider.
An upper bound on a radius or value that holds on this enclosure holds for the architecture, whereas a violation can stem from the overapproximation.
A nonempty consistent set or a nonzero radius on the enclosure does not carry over either, so \approach marks such verdicts as enclosure-based.

Propagation also records how the sources reach each element, its \emph{trace}.
\begin{definition}[Trace]
\label{def:trace}
A path $\pi$ from source $s$ to element $e$ in the dependency graph scales a variation of $s$ by its \emph{transfer} $M_\pi$, the product of the transfer coefficients $M_{R,j}$ along it.
The \emph{trace} $\Pi_e(s)$ is the set of these paths, and $\Pi_e$ collects the traces of all sources.
\end{definition}
For affine relations, the trace determines the propagated set: summing over the paths $\pi\in\Pi_e(s)$, the generator columns of $e$ owned by $s$ are $\sum_{\pi}M_\pi\,G_s$.
Paths from one source thus add on its own factors, preserving their common origin, and a source with $\Pi_e(s)=\emptyset$ has zero columns in $G_e$.
In checkout, both query-time paths add to one source term (Fig.~\ref{fig:unfold}), so one revision affects both, and transfers of opposite sign cancel.

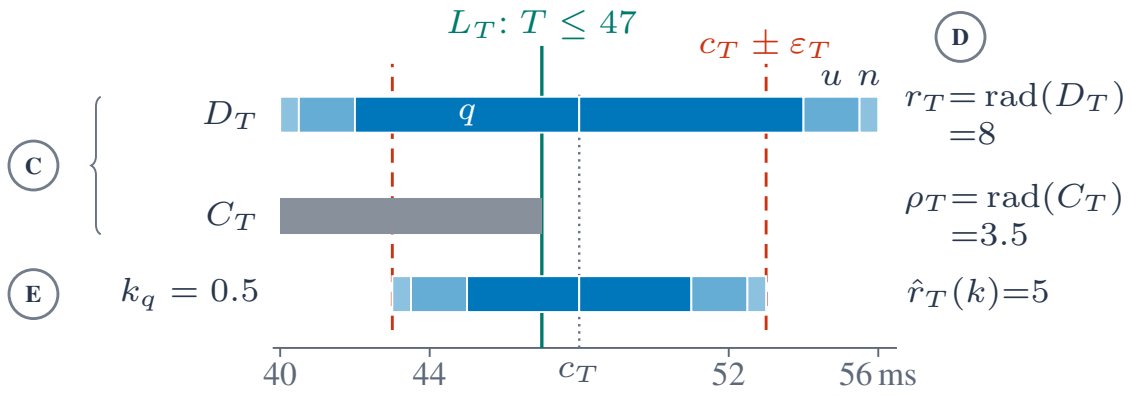
\begin{figure}[t]
\centering
\resizebox{0.85\columnwidth}{!}{
\begin{tikzpicture}[font=\scriptsize, text=ICDark, x=2.75mm, y=4.4mm,
  lbl/.style={anchor=east, inner sep=1pt, align=right},
  val/.style={inner sep=1pt, font=\scriptsize},
  rad/.style={anchor=west, inner sep=.5pt, font=\scriptsize, align=left},
  badge/.style={circle, draw=ICDark!65, fill=white, line width=.6pt, minimum size=3.6mm,
    inner sep=0pt, font=\tiny\bfseries}]
\colorlet{cq}{srcOther}\colorlet{cu}{srcOther!60}\colorlet{cn}{srcOther!45}
\def\h{.30}
\draw[ICDark!75] (39.8,-.9) -- (56.5,-.9);
\foreach \t in {40,44,52} {\draw[ICDark!75] (\t,-.9) -- (\t,-1.05) node[below,val] {\t};}
\draw[ICDark!75] (56,-.9) -- (56,-1.05) node[below,val] {56\,ms};
\draw[okInk, line width=.7pt] (47,-.9) -- (47,4.15) node[above,val,text=okInk] {$L_T$: $T\le47$};
\draw[violInk, densely dashed, line width=.6pt] (43,-.6) -- (43,3.85);
\draw[violInk, densely dashed, line width=.6pt] (53,-.6) -- (53,3.85) node[above,val,text=violInk] {$c_T\pm\varepsilon_T$};
\draw[ICDark!70, densely dotted, line width=.5pt] (48,-.9) -- (48,3.4);
\node[val, text=ICDark!85, anchor=north] at (48,-1.05) {$c_T$};
\node[badge] at (58.2,4.3) {D};
\node[badge] at (33.4,2.15) {C};
\draw[decorate,decoration={brace,amplitude=2pt},ICDark!70] (35.2,1.0) -- (35.2,3.3);
\def\y{3.0}
\node[lbl] at (39.6,\y) {$D_T$};
\foreach \a/\b/\c in {40/40.5/cn, 40.5/42/cu, 42/48/cq, 48/54/cq, 54/55.5/cu, 55.5/56/cn}
  \fill[\c, draw=white, line width=.4pt] (\a,\y-\h) rectangle (\b,\y+\h);
\node[rad] at (56.6,\y) {$r_T{=}\operatorname{rad}(D_T)$\\$\phantom{r_T}{=}8$};
\node[val, text=white] at (45,\y) {$q$};
\node[val] at (54.75,\y+.62) {$u$}; \node[val] at (55.75,\y+.62) {$n$};
\def\y{1.3}
\node[lbl] at (39.6,\y) {$C_T$};
\fill[ICDark!55] (40,\y-\h) rectangle (47,\y+\h);
\node[rad] at (56.6,\y) {$\rho_T{=}\operatorname{rad}(C_T)$\\$\phantom{\rho_T}{=}3.5$};
\def\y{0}
\node[badge] at (33.4,\y) {E};
\node[lbl] at (39.6,\y) {$k_q=0.5$};
\foreach \a/\b/\c in {43/43.5/cn, 43.5/45/cu, 45/48/cq, 48/51/cq, 51/52.5/cu, 52.5/53/cn}
  \fill[\c, draw=white, line width=.4pt] (\a,\y-\h) rectangle (\b,\y+\h);
\node[val, anchor=west] at (56.6,\y) {$\hat r_T(k){=}5$};
\end{tikzpicture}}
\caption{Latencies in checkout: propagated and consistent set, their radii against the bound (dashed), and the set after halving the query-time uncertainty. Letters: steps of Fig.~\ref{fig:approach-overview}.}
\label{fig:ranges}
\end{figure}

The local value limits declared at $e$ in the Characterize step, such as the latency objective of checkout, select the propagated values acceptable at $e$.
\begin{definition}[Consistent set]
\label{def:consistent}
Let $L_e$ be the set of values that satisfy the local value limits of $e$, each a linear inequality on $x_e$.
The \emph{consistent set}
\begin{equation}
C_e=D_e\cap L_e
\label{eq:consistent}
\end{equation}
collects the propagated values that satisfy them, and its radius is the consistent radius $\rho_e$ (Fig.~\ref{fig:ranges}).
The element is \emph{consistent under uncertainty} if $C_e$ is nonempty, that is, if the relations and the limits admit a common value.
\end{definition}
For checkout, intersecting $D_T=[40,56]\,\mathrm{ms}$ with $T\le47\,\mathrm{ms}$ gives $C_T=[40,47]\,\mathrm{ms}$ (Fig.~\ref{fig:ranges}).
Since $L_e$ is given by linear inequalities, $C_e$ remains a constrained zonotope~\cite{scott2016constrained}.
An empty intersection makes the consistent radius undefined.
A rule is only checked, so a violated rule does not shrink the sets.
Likewise, a limit rejects values at $e$ but does not reach back to the sources, so elements that depend on $e$ are computed from $D_e$, not from $C_e$.

\subsection{Scoring Elements and Sources}
\label{sec:assess}

The fourth question is whether each rule holds and, if not, which sources are responsible.
For checkout, $8\,\mathrm{ms}$ propagate to the latency against a bound of $5\,\mathrm{ms}$, and the query time accounts for $6$ of the $8$.
Formally, the radius of a nonempty scalar set $I$, half the width of its interval hull~\cite{moore2009introduction}, is
\begin{equation}
\operatorname{rad}(I)=\tfrac12\left(\max_{x\in I}x-\min_{x\in I}x\right).
\label{eq:halfwidth}
\end{equation}
The two radii are $r_e=\operatorname{rad}(D_e)$ and $\rho_e=\operatorname{rad}(C_e)$.
For a constrained zonotope, the extrema are computed by two linear programs over its factors and constraints~\cite{scott2016constrained}.
An empty set has an undefined radius, not zero uncertainty.
Since $C_e\subseteq D_e$, local value limits cannot increase the radius.

Each rule is evaluated using the conditions of Table~\ref{tab:conditions}.
For a bound on the propagated radius, the excess is $v_e=\max(0,r_e-\varepsilon_e)$, and a bound on the consistent radius uses $\rho_e$ instead.
At checkout, $r_T=8\,\mathrm{ms}$ violates the $5\,\mathrm{ms}$ bound by $3\,\mathrm{ms}$, while $\rho_T=3.5\,\mathrm{ms}$ satisfies it (Fig.~\ref{fig:ranges}).
The same element thus violates the bound on one radius and satisfies it on the other, and the rule states which radius it bounds.

When a rule is violated, the propagated radius is attributed to the sources.
\begin{definition}[Contribution]
\label{def:contribution}
Each factor in $D_e$ belongs to a source or to the nonlinear remainder, and the selector $P_s$, a diagonal matrix with ones at the factors of source $s$ and zeros elsewhere, keeps those factors and removes the others.
The \emph{contribution} of $s$ to $e$ is
\begin{equation}
a_e(s)=\operatorname{rad}\bigl(\{G_eP_s\xi\mid\xi\in\Xi_e\}\bigr),
\label{eq:attrib}
\end{equation}
and the same operation on the remainder factors gives $a_e(\lambda)$.
\end{definition}
The selector changes only the set whose radius is measured, whereas the constraints $\Xi_e$ remain in force.
Without constraints, $r_e=\|G_e\|_1$ and $a_e(s)=\|G_eP_s\|_1$ need no linear program, and constraints can only reduce these values.
An upstream source can contribute zero because its effects cancel along its paths or its factors are constrained.
Across a nonlinear relation, the part of its effect beyond the linearization lies in the remainder, so $a_e(s)$ can understate it.
Since the sources are independent, the contributions and the remainder partition the propagated radius, $r_e=\sum_s a_e(s)+a_e(\lambda)$.
In checkout, $G_T=(6,1.5,0.5)$ on the factors $(\xi_q,\xi_u,\xi_n)$, so $q$, $u$, and $n$ contribute $6$, $1.5$, and $0.5\,\mathrm{ms}$, which sum to $r_T=8\,\mathrm{ms}$.


\subsection{Adjusting Source Specifications}
\label{sec:attribute}
The last question is which source specifications to revise when a rule is violated.
The architect wants to know what a proposed revision would achieve, whether any permitted revision can satisfy the rules, and which revision changes the sources the least.

\paragraph{Predicting a revision}
A revision reduces the uncertainty declared for some sources, that is, the radius of their sets, and its effect follows from the current representation without rerunning propagation.
\begin{definition}[Revision]
\label{def:revision}
A \emph{revision} $k$ scales the generator columns of each source $s$ by a revision factor $k_s\in[0,1]$, which gives $G_e(k)$.
Its effect at $e$, the \emph{revision response}, is the set of values under revision $k$ and its radius,
\begin{equation}
\widehat D_e(k)=\{c_e+G_e(k)\xi\mid\xi\in\Xi_e\},\, \, 
\hat r_e(k)=\operatorname{rad}\bigl(\widehat D_e(k)\bigr),
\label{eq:counterfactual}
\end{equation}
\end{definition}
A factor of $1$ keeps the radius of the source, $0.5$ halves it, and $0$ removes it, while centers, constraints, and remainder columns stay unchanged.
Each team declares how far its source may be narrowed as a lower bound $k_s^{\min}$ on $k_s$, so $k_s^{\min}=1$ means the source cannot be revised.
We require the center of each revisable source to lie in its set, so that every revision narrows it, which holds for all sources of our subjects.

Since affine propagation is linear in the generator columns, renewed propagation from the revised sources yields the same $G_e(k)$~\cite{de2004affine,scott2016constrained}, so along affine paths the revision response equals renewed propagation.
Where a revised source reaches a nonlinear relation, its linearization and remainder bound hold only on the input ranges before revision, so the revision response need not enclose what renewed propagation computes.
\approach counts such revisions only once renewed propagation confirms them.
For independent sources and a revision of $s$ alone, the radius under revision $k$ is
\begin{equation}
\hat r_e(k)=r_e-(1-k_s)\,a_e(s),
\label{eq:source-scaling}
\end{equation}
so the effect of narrowing each candidate source follows from its contribution, without evaluating the revision response per candidate.

\paragraph{Deciding whether a revision exists}
A violated rule may lie beyond what the teams can change, so \approach first decides whether any permitted revision can satisfy it.
\begin{definition}[Realizability]
\label{def:realizable}
A conjunction of propagated-radius and upper value bounds is \emph{realizable} if some revision (Def.~\ref{def:revision}) satisfies all of them in the revision response, and \emph{unrealizable} otherwise.
\end{definition}
For independent checkout sources, leaving $q$ unrevised leaves $6\,\mathrm{ms}$ of uncertainty even if $u$ and $n$ are removed.
The $5\,\mathrm{ms}$ bound is then unrealizable.

Realizability is again decided by a linear program.
The extrema of $\widehat D_e(k)$ are linear programs over the factors, and by LP duality each has an optimum that is linear in both the revision $k$ and the dual variables, so a propagated-radius or upper value bound becomes a set of linear constraints on $k$ (the dual form is in the replication package).
Existence is jointly decided for rules that share sources.
Rules on the consistent radius, with disjunctions, or with source bounds are audited and scored but not revised in this paper.

Either outcome is reported only when verified: realizability with a revision assignment, unrealizability with an infeasibility certificate, both checked in exact rational arithmetic.
If neither verifies, it reports undecided.
Along affine paths, the revision response equals renewed propagation for every revision, so both verdicts hold for the declared architecture.
Across nonlinear relations, the architectural verdict remains undecided until renewed propagation confirms a proposed revision.

\paragraph{Computing a revision}
Among the revisions that satisfy the rules, \approach proposes one that changes the sources the least.
For the propagated-radius and upper value bounds of rules that share sources, it minimizes the total \emph{reduction}, the summed fractional reduction of the sources' radii:
\begin{equation}
\begin{aligned}
\min_k\ &\sum_s(1-k_s)\quad\text{s.t.}\\
&\hat r_e(k)\le\varepsilon_e,\ \ \max\widehat D_e(k)\le\nu_e,\ \ k^{\min}\le k\le 1.
\end{aligned}
\label{eq:joint}
\end{equation}
The objective sums how much each source is tightened: an unchanged source adds zero, a halved source $0.5$, and per-source weights $w_s(1-k_s)$ can express that some sources are harder to tighten.
The first constraint keeps the radius under revision within the bound of each propagated-radius rule.
The second keeps the largest value under revision within each upper value bound, and the third restricts every source to what its team permits.
All constraints are linear in $k$, as shown above for realizability, so Eq.~\eqref{eq:joint} is a linear program, in the form of a worst-case tolerance allocation~\cite{chase1991survey}.
Its solution is the proposed revision.
\approach verifies that it satisfies the bounds in exact rational arithmetic and reports its optimality gap $\gamma$, the distance of its objective to an exact lower bound.
Along affine paths, the proposal and its gap hold for the declared architecture.

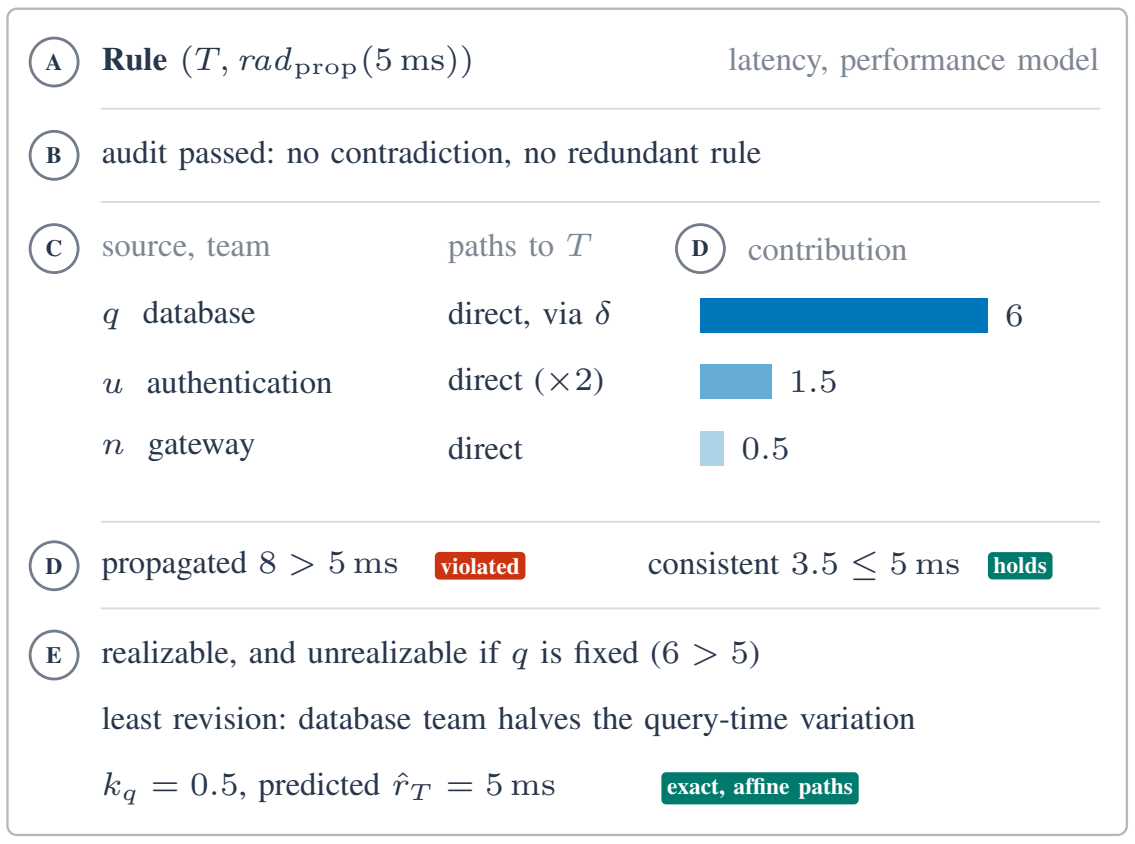
\begin{figure}[t]
\centering
\resizebox{0.85\columnwidth}{!}{
\begin{tikzpicture}[font=\scriptsize, text=ICDark, x=1mm, y=1mm,
  hd/.style={font=\scriptsize\bfseries, anchor=west, inner sep=0pt},
  tx/.style={anchor=west, inner sep=0pt},
  mu/.style={anchor=west, inner sep=0pt, text=ICDark!60},
  tag/.style={anchor=west, inner sep=1.2pt, rounded corners=1pt, font=\tiny\bfseries, text=white},
  badge/.style={circle, draw=ICDark!65, fill=white, line width=.6pt, minimum size=3.6mm,
    inner sep=0pt, font=\tiny\bfseries}]
\colorlet{cq}{srcOther}\colorlet{cu}{srcOther!60}\colorlet{cn}{srcOther!32}
\def\W{84}\def\L{7}
\draw[ICDark!35, line width=.5pt, rounded corners=2pt] (0,0) rectangle (\W,-62);
\node[badge] at (3.5,-4) {A};
\node[hd] at (\L,-4) {Rule $(T,\mathit{rad}_{\mathrm{prop}}(5\,\mathrm{ms}))$};
\node[mu, anchor=east] at (\W-2,-4) {latency, performance model};
\draw[ICDark!18] (\L,-7.5) -- (\W-2,-7.5);
\node[badge] at (3.5,-11) {B};
\node[tx] at (\L,-11) {audit passed: no contradiction, no redundant rule};
\draw[ICDark!18] (\L,-14.5) -- (\W-2,-14.5);
\node[badge] at (3.5,-18) {C};
\node[mu] at (\L,-18) {source, team};
\node[mu] at (33,-18) {paths to $T$};
\node[badge] at (52,-18) {D};
\node[mu] at (55.5,-18) {contribution};
\foreach \y/\s/\name/\pth/\a/\c in {
  -23/q/database/{direct, via $\delta$}/6/cq,
  -28/u/authentication/{direct ($\times2$)}/1.5/cu,
  -33/n/gateway/direct/0.5/cn}{
  \node[tx] at (\L,\y) {$\s$ \ \name};
  \node[tx] at (33,\y) {\pth};
  \fill[\c] (52,\y-1.3) rectangle ++(\a*3.6,2.6);
  \node[tx] at (52+\a*3.6+1.2,\y) {$\a$};
}
\draw[ICDark!18] (\L,-38.5) -- (\W-2,-38.5);
\node[badge] at (3.5,-41.8) {D};
\node[tx] at (\L,-41.8) {propagated $8>5\,\mathrm{ms}$};
\node[tag, fill=violInk] at (32,-41.8) {violated};
\node[tx] at (48,-41.8) {consistent $3.5\le5\,\mathrm{ms}$};
\node[tag, fill=okInk] at (73.5,-41.8) {holds};
\draw[ICDark!18] (\L,-45) -- (\W-2,-45);
\node[badge] at (3.5,-48.5) {E};
\node[tx] at (\L,-48.5) {realizable, and unrealizable if $q$ is fixed ($6>5$)};
\node[tx] at (\L,-53.5) {least revision: database team halves the query-time variation};
\node[tx] at (\L,-58.5) {$k_q=0.5$, predicted $\hat r_T=5\,\mathrm{ms}$};
\node[tag, fill=okInk] at (49,-58.5) {exact, affine paths};
\end{tikzpicture}}
\caption{\approach report for the checkout rule. Letters mark the steps of Fig.~\ref{fig:approach-overview} that produce each part.}
\label{fig:report}
\end{figure}

For independent checkout sources, halving the query-time uncertainty reduces the propagated radius from $8\,\mathrm{ms}$ to $5\,\mathrm{ms}$ with the least total reduction.
The database team meets this target as it sees fit, by measuring the query time more precisely or by making it vary less, for example through provisioning.
Meeting the bound does not ensure the latency objective: with $k_q=0.5$, latency still ranges over $[43,53]\,\mathrm{ms}$.
Fig.~\ref{fig:report} shows the report \approach produces for the rule, which states for each team what to change and whether the result is exact.

\paragraph{Revisions across nonlinear relations}
Across nonlinear relations, Eq.~\eqref{eq:joint} keeps each remainder at its declared size, although the remainder shrinks when the inputs of its relation shrink.
\approach therefore computes two heuristic revisions and proposes the one that reduces less.
The first scales each remainder by the largest revision factor of its inputs, squared for a Taylor remainder, which shrinks quadratically with the input width.
The second reduces sources in decreasing order of contribution.
\approach confirms the proposal by renewed propagation and does not certify its optimality.

\paragraph{Coupled sources}
Declared couplings between distinct sources and further determining relations add rows $a\xi=d$ over the factors to the constraints of $\Xi_e$.
Contributions then bound but no longer partition the propagated radius.
Under a coupling $\xi_n=-\xi_q$ in checkout, $r_T$ falls to $7\,\mathrm{ms}$ while the contributions still sum to $8$, and removing the uncertainty of $n$ raises $r_T$ to $7.5\,\mathrm{ms}$, so Eq.~\eqref{eq:source-scaling} is neither exact nor conservative.
The revision response keeps the joint constraints, so Eq.~\eqref{eq:joint} remains a linear program.
A row is \emph{scale-invariant} under $k$ if scaling the source blocks of $a$ by $k_s$ multiplies all its nonzero coefficients by one factor $\alpha\neq0$ with $\alpha d=d$.
\begin{proposition}[Agreement with renewed propagation]
\label{prop:counterfactual}
If (i) every row added by a further determining relation is scale-invariant under $k$, and (ii) no revised source reaches a nonlinear relation upstream of $e$, then renewed propagation from the revised sources yields $\widehat D_e(k)$.
\end{proposition}
\emph{Proof sketch.} In dependency order, affine propagation commutes with scaling the source columns~\cite{de2004affine,scott2016constrained}, (ii) leaves the inputs and enclosures of every nonlinear relation unchanged, and (i) keeps the solutions of each added row.
Condition (i) does not depend on $k$ and (ii) holds for all revisions once the revised sources are fixed, so when both hold, unrealizability and the gap transfer to the architecture as well.
Otherwise, \approach confirms only the proposed revision and reports the architectural verdict as undecided.
The full proof is in the replication package.

\section{Evaluation}
\label{sec:eval}
We evaluate the four analysis steps of \approach, Audit to Adjust.
The goal is to establish whether \approach attributes violations to the right sources and proposes smaller revisions than existing strategies, at a cost that fits into model analysis.
Each question is first answered on UncertainTree~\cite{hagel2026uncertaintree}, a mechanical multi-model system, and then across all subjects.

\begin{description}[leftmargin=1.2em,itemsep=1pt,topsep=2pt]
  \item[RQ1: Audit.]
   Does the audit detect malformed, contradictory, and redundant rules, and does the choice of radius change verdicts?
  \item[RQ2: Unfold.]
  Are the propagated sets exact for affine relations and sound enclosures for nonlinear ones?
  \item[RQ3: Score.]
  Is the largest contribution the best single revision, where is its source, and how many sources suffice?
  \item[RQ4: Adjust.]
  Are the revisions certified and smaller than those of other strategies, and which rules are unrealizable?
\end{description}

\subsection{Study Design}
\label{sec:eval-design}

\paragraph{Subjects}
We use two exemplars, six AADL systems, the systems of four Modelica libraries, and eleven systems across eleven cyber-physical domains that we modeled (Table~\ref{tab:subjects}), and fixtures, small synthetic inputs with hand-derived expected results.
\approach is implemented in MATLAB on CORA~\cite{althoff2016cora}, with \texttt{linprog} for the linear programs and exact rational arithmetic for certification.
Subjects, implementation, all results, and the treatment of coupled sources with its proof and fixtures are in the replication package \footnote{\label{fn:repo}\faGithub \,\url{https://github.com/DE-TUM/CAUSA}}.

The exemplars are CoCoME~\cite{heinrich2016cocome}, a software-intensive reference architecture, and UncertainTree, whose 15 scenario files describe the brake of an electric racing vehicle.
Neither declares an uncertainty bound or a response-time limit.
For CoCoME, we set a response-time limit of $13.2\,\mathrm{ms}$, $15\%$ above the nominal value, and a propagated-radius bound of $1.74\,\mathrm{ms}$, the remaining margin.
For UncertainTree, we bound the propagated radius of the brake overlap by $2$ and $4\,$mm, where the overlap depends on the caliper position and the disc diameter, each declared in another model, and declare a local limit that the overlap be at most zero.

The AADL subjects are six example systems of the OSATE tool environment~\cite{osate}, with one model per AADL package, organized by concern, such as functional, software, and platform.
We extract each end-to-end flow and its latency budget as an affine sum of its contributors, using a reimplementation of OSATE's instance model and latency analysis~\cite{feiler2007flow}, which reproduces OSATE's results on all 35 comparable regression flows.
The 21 latency requirements written by the authors of the examples apply to 36 flows and budgets, and each gives a maximum bound and a jitter bound at half-width.
There are 72 rules in total, which mirror OSATE's own checks.
In variant A, every latency range is a source, including those OSATE derives from sampling and deadlines, and in variant B, our primary evidence, only the ranges the authors declared.

The library systems are the 82 example systems of the Modelica Standard Library~\cite{modelica-msl}, Buildings~\cite{wetter2014modelica}, AixLib~\cite{muller2016aixlib}, and IDEAS~\cite{jorissen2018implementation} whose connections all resolve and that share at least two parameters between components~\cite{anonymized}.
Each component instance is a model, each parameter an element, and each binding equation a relation.
Each shared parameter is a source, with an interval from a standard where one applies (52 sources) and $\pm10\%$ otherwise (207), and we bound each derived quantity of a toleranced type by its standard tolerance class~\cite{international2015iec,international2017iec,standard201760034,iso276811989,EN50160_2022}, which gives 779 rules in 74 systems. 

The modeled systems range from an electric racing vehicle to the DeltaIoT network~\cite{iftikhar2017deltaiot}, with four to seven models in each category.
Of its 808 values and relation coefficients, 264 cite a source, and 544 are calibrated from public datasets, with provenance in the replication package.
Its three rules per domain are ours, with thresholds fixed before any analysis, and each rule with its scoped element forms a pair.

\begin{table}[t]
  \centering
\caption{Evaluation subjects, each item counted once, relations per equation. AADL sources: variant A / B.}
  \label{tab:subjects}
  \footnotesize
  \setlength{\tabcolsep}{2pt}
  \begin{tabular*}{\columnwidth}{@{\extracolsep{\fill}}lrrrrrr@{}}
    \toprule
    Subject & Models & Elem. & Rel. & Sources & Scoped & Rules \\
    \midrule
    CoCoME & 6 & 8 & 3 & 4 & 1 & 2 \\
    UncertainTree & 4 & 35 & 18 & 8 & 1 & 2 \\
    AADL systems & 21 & 279 & 102 & 144\,/\,48 & 36 & 72 \\
    Modelica libraries & 1430 & 6186 & 1688 & 259 & 779 & 779 \\
    Modeled systems& 60 & 434 & 172 & 208 & 26 & 33 \\
    \bottomrule
  \end{tabular*}
\end{table}
\paragraph{Baselines}
We compare \approach with strategies an architect could instead apply, all restricted to sources that reach the violated element $e$ along the trace.
For RQ3, which asks whether the attributed source is the right one to revise, each strategy removes one source, and we measure how much of the violation that removal resolves.
\approach removes the source with the largest contribution $a_e(s)$, and \emph{what-if analysis}, which propagates again once per source, serves as the reference for the best removal.
As a check of the representation, the \emph{unconstrained ranking} orders sources as first-order sensitivity would~\cite{de2004affine,goubault2011static}.
\emph{Impact analysis}~\cite{hahner2023architecture} names every source that reaches $e$ without ranking them, which we reproduce from the trace and compare with how many sources \approach needs to cover the excess.
For RQ4, which asks how small a revision can be, each strategy reduces several sources until the rule holds, and we measure the total reduction.
\approach solves Eq.~\eqref{eq:joint}, its ablation does so with coefficient magnitudes and without constraints, and \emph{greedy by contribution} reduces sources in decreasing order of $a_e(s)$ and scales the last one to the bound.
\emph{Reduce-all} scales all sources by one common factor~\cite{chase1991survey}, and \emph{equal tolerance} reduces the radius of every source by the same amount, reported where the sources share a unit.
Variance-based indices~\cite{owen2014sobol,song2016shapley} rank independent affine sources identically to contributions and are not compared separately.

\paragraph{Measures}
A revision \emph{resolves} a violation if the propagated radius falls to or below the declared bound $\varepsilon_e$.
For RQ3, we report the share $(r_e-r_e')/v_e$ of the excess $v_e$ (Sec.~\ref{sec:assess}) that a removal achieves, where $r_e'$ is the radius after removal, propagated again for every strategy including \approach, so the comparison does not depend on the exactness of the revision response, which RQ4 reports separately.
For RQ4, we report the total reduction $\sum_s(1-k_s)$ and the ratio of reduce-all to \approach per rule.
Both are aggregated by medians.
Permitted revisions allow removal, $k_s^{\min}=0$, except on the libraries, where $k_s^{\min}$ follows the tightest tolerance class of each source type.
Timings are medians of three runs after one discarded warm-up on a laptop (Intel Core i7-1355U, 16\,GB).

\subsection{RQ1: Audit}
\label{sec:eval-audit}
We run the audit on the declared rule sets of all subjects and on rule sets with injected defects, and check its verdicts against a second implementation.
On UncertainTree, the $2$ and $4\,$mm rules are compatible when declared together, and the audit reports the $4\,$mm rule as redundant, since the $2\,$mm rule implies it, with an exact certificate for the implication and a verified value showing that the rule is not vacuous.
We therefore treat the two bounds as alternative rule sets in RQ3 and RQ4, a strict and a lenient requirement on the same element.


The declared rules of the modeled systems and the 779 library rules contain no contradictory, redundant, or vacuous rules.
Of the 11 source-specific rules of the modeled systems, written before the audit existed, 10 name intermediate elements rather than root sources, which the audit reports as malformed.
Beyond the declared rules, seven mutation operators inject contradictions, redundancies, vacuous source bounds, and duplicated rules into 227 mutants, of which 223 carry a defect, and 4 are controls.
\approach detects all 223 injected defects, passes all 4 controls, and reports no false defects.
On the AADL systems, the audit detects all 212 injected defects in variant A and all 173 in B, and it reports 5 authored jitter requirements of B as vacuous, since no declared uncertainty reaches their flows in this variant, whereas in A the derived ranges do.
On the 947 rules of the 227 mutant rule sets, a second implementation on an SMT solver agrees on all verdicts.
Every reported redundancy is confirmed after propagation, and the choice of radius does not change the verdict on the rules of the modeled systems.

Overall, the audit finds every injected defect without false reports, and among the declared rules it finds the malformed source bounds of the modeled systems and the vacuous jitter requirements of AADL variant B.

\subsection{RQ2: Unfold}
\label{sec:eval-unfold}

We compare the propagated sets with an independent oracle on affine elements and check the enclosures of nonlinear elements by sampling and verified remainder bounds.
The oracle computes the exact range of each element by one linear program over its sources and upstream relations, without the zonotope library.
On UncertainTree, where the overlap uncertainty of $8\,$mm propagates along affine paths only, it reproduces the range $[-7.5, 8.5]$ with zero difference.
Across the modeled systems and exemplars, the oracle agrees on the propagated and consistent sets of all 572 affine elements, counted once per scenario file, to a relative difference of $4.1\cdot10^{-15}$, and on all AADL rules of both variants to $3.0\cdot10^{-14}$.
For the nonlinear elements of the modeled systems, exemplars, and fixtures, every sample lies inside the computed enclosure, and the remainder bounds of 9 Taylor and 2 minimum and maximum relations are verified in 128-bit interval and exact rational arithmetic.
For the 99 library quantities obtained via nonlinear relations, whose remainder bounds we check by sampling only, none of the 20{,}000 samples and no corner of the source boxes fall outside their enclosures.

Propagated sets are exact up to rounding along affine paths and enclose all samples across nonlinear relations.

\subsection{RQ3: Score}
\label{sec:eval-score}
We report whether the largest contribution is the best single removal, where its source lies, and how many sources suffice, relative to the strategies in Sec.~\ref{sec:eval-design}.
\begin{table*}[t]
  \centering
  \caption{Attribution and revision per subject. Medians over rules with several sources. Rules by the authors of the examples, assigned by tolerance class, or ours. AADL: jitter rules only. Libraries: revisions per group of rules that share sources, 96 groups.}
  \label{tab:results}
  \footnotesize
  \setlength{\tabcolsep}{3pt}
  \begin{tabular*}{\textwidth}{@{\extracolsep{\fill}}llcccccccc@{}}
    \toprule
    & & & \multicolumn{3}{c}{RQ3: Score} & \multicolumn{4}{c}{RQ4: Adjust} \\
    \cmidrule(lr){4-6}\cmidrule(lr){7-10}
    & & Violated rules & \multicolumn{2}{c}{Largest contribution} & Sources, median & \multicolumn{3}{c}{Revisions} & Reduce-all, \\
    \cmidrule(lr){4-5}\cmidrule(lr){7-9}
    Subject & Rules by & (several sources) & other model & best removal & reach / suffice & certified & confirmed & unrealizable & median ratio \\
    \midrule
    UncertainTree   & ours     & 2 (2)    & 2  & 2  & 2 / 1.5 & 2  & 0 & 0  & 1.19 \\
    CoCoME          & ours     & 2 (2)    & 2  & 2  & 4 / 2   & 0  & 2 & 0  & 1.47 \\
    AADL B          & authors  & 4 (4)    & 4  & 4  & 2 / 1   & 4  & 0 & 0  & 2.00 \\
    AADL A          & authors  & 32 (32)  & 16 & 32 & 6 / 3.5 & 32 & 0 & 0  & 2.10 \\
    Modeled systems & ours     & 18 (16)  & 6  & 16 & 5 / 2   & 17 & 1 & 0  & 2.00 \\
    Libraries       & assigned & 401 (47) & 47 & 45 & 2 / 2   & 69 & 9 & 18 & 1.00 \\
    \bottomrule
  \end{tabular*}
\end{table*}

\begin{figure}[t]
\centering
\includegraphics[width=0.90\columnwidth]{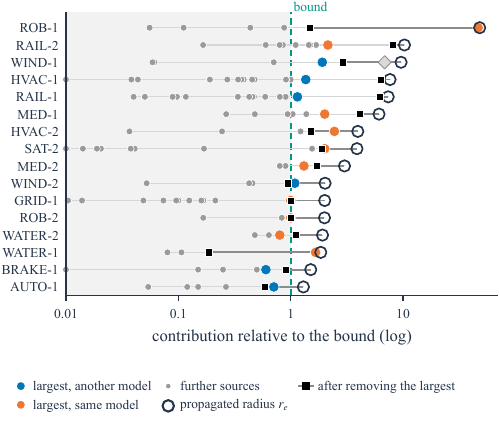}
\caption{Contributions relative to the bound on the 16 multi-source modeled-system pairs, sorted by propagated radius (circle). Large dot: largest contribution, blue if in another model. Square: radius after removing it.}
\label{fig:attribution}
\end{figure}

On UncertainTree, both overlap rules are violated, and the report attributes $5\,$mm of the propagated $8\,$mm to the caliper position, $3\,$mm to the disc diameter, and nothing to the five other elements on the paths.
Under the zero-overlap limit, the consistent radius is $3.75\,\mathrm{mm}$.
Removing the caliper position after propagating again leaves $3\,$mm, which meets the $4\,$mm bound but not the $2\,$mm bound, and removing the disc diameter leaves $5\,$mm, which meets neither.
\approach selects the caliper position, in agreement with what-if analysis and the unconstrained ranking.

Table~\ref{tab:results} shows attribution for all subjects.
The largest contribution is the best single removal on every AADL rule and modeled-system pair and on 45 of the 47 library rules with several sources, where the two exceptions have three tied sources, and its removal alone resolves 4 of the 16 pairs (Fig.~\ref{fig:attribution}).
The ranking by contribution matches the one after propagating again for 15 of 16 modeled-system pairs, all but WIND-1, where two minor sources swap, and the ranking also matches on the nonlinear elements.
The ablation without constraints can differ only where a source is constrained, which holds on the modeled systems alone, and there it selects the same source on 15 of 16 pairs.
On RAIL-1, a constraint within one source lowers its contribution below that of the source \approach selects, which the unconstrained ranking misses.
The source with the largest contribution lies in a package other than the constrained element for all 4 violated AADL rules in variant B and 16 of 32 in A, and in another model for 6 of the 16 modeled-system pairs, some up to three models away (Fig.~\ref{fig:attribution}).
Impact analysis names every source that reaches the violation, a median of 2 to 6 per subject, whereas a median of 1 to 3.5 suffices when sources are removed by decreasing contribution.
This is strictly fewer on all 16 modeled-system pairs, 35 of 36 AADL rules, and 21 of the 35 affine library rules.
The source to revise often lies in another model or package than the constrained element, and on the modeled systems and AADL rules fewer sources suffice than reach the violation, a sufficient, though not necessarily smallest, set of revision candidates.

\subsection{RQ4: Adjust}
\label{sec:eval-adjust}
We report the revisions \approach proposes and their certification, their reduction relative to the strategies of Sec.~\ref{sec:eval-design}, the rules no permitted revision can meet, the cases where shared sources or nonlinear relations matter, and the cost.

\begin{figure}[t]
\centering
\includegraphics[width=0.9\columnwidth]{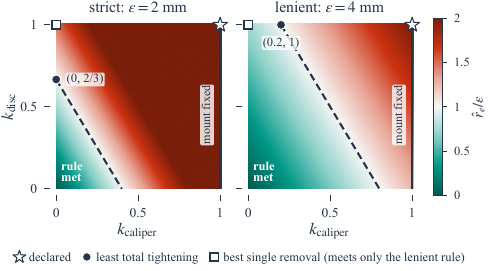}
\caption{Revision factors of caliper and disc for the $2\,$mm (left) and $4\,$mm rule (right). Below the dashed line the rule holds. Star: as declared. Dot: least revision. Square: best single removal.}
\label{fig:adjust-ut}
\end{figure}

\paragraph{Least revisions}
Fig.~\ref{fig:adjust-ut} shows every revision of the UncertainTree overlap as a point $(k_{\text{caliper}},k_{\text{disc}})$, with $\hat r_e=5k_{\text{caliper}}+3k_{\text{disc}}$ from Eq.~\eqref{eq:counterfactual}.
The least revision of Eq.~\eqref{eq:joint} sets the caliper to $0.2$ for the $4\,$mm rule, and for the $2\,$mm rule removes the caliper and sets the disc to $2/3$, which renewed propagation confirms for both.
In OSATE's latency case study, the actuator's flow sink carries an authored budget of $5$ to $7\,\mathrm{ms}$, which OSATE's latency analysis never checks, since it checks only end-to-end flows.
In variant B, \approach propagates $12$ to $15\,\mathrm{ms}$, so the propagated radius of $1.5\,\mathrm{ms}$ exceeds the jitter bound of $1\,\mathrm{ms}$, with $1.0\,\mathrm{ms}$ from the collecting and $0.5\,\mathrm{ms}$ from the displaying thread, both declared in the software package while the budget sits in the functional package.
The least revision reduces the declared execution time of the collecting thread from $[1,3]$ to $[1.5,2.5]\,\mathrm{ms}$, a target its team can meet by bounding the work per period, whereas the authored $7\,\mathrm{ms}$ maximum is violated by the nominal latency itself and lies beyond any revision of uncertainty.
Every affine revision in Table~\ref{tab:results} is certified, with a gap of at most $5\cdot10^{-10}$, apart from one at $1.2\cdot10^{-6}$, the retry margin of the solver, whereas the 9 nonlinear library groups are confirmed by renewed propagation.
\paragraph{Against the baselines}
Greedy by contribution reaches the same revisions, as Eq.~\eqref{eq:source-scaling} implies for independent sources and a single bound, except in the one library group below.
Reducing all sources uniformly requires a median of $2.0$ times the reduction of \approach per rule on the modeled systems, and $2.0$ and $2.1$ times in AADL variants B and A, compared to $5.0$ and $2.5$ times for equal tolerance.
Neither baseline needs less on any rule or group, because every team then cuts its uncertainty rather than only the teams whose sources contribute most.
Weighting each source by the inverse of its radius leaves the revised sources unchanged on the AADL rules of variant B and the CoCoME limit.

\paragraph{Unrealizable rules}
If the caliper position cannot be revised, $k_{\text{caliper}}=1$, both UncertainTree rules are unrealizable, since the caliper alone contributes $5\,$mm (Fig.~\ref{fig:adjust-ut}).
In the AADL systems, 26 of the 36 value bounds per variant, such as the $7\,\mathrm{ms}$ maximum, are already violated by the nominal latency, here $13.5\,\mathrm{ms}$, which no reduction of uncertainty can fix, so Table~\ref{tab:results} omits them.
On the libraries, \approach decides all 96 groups into which shared sources connect the 401 violated rules within a system, with certified revisions for 69, revisions confirmed by renewed propagation for 9, and certified unrealizability for 18 groups with 80 rules.
Each contains a rule reached along affine paths only whose propagated radius still exceeds the bound at $k^{\min}$.
Sixteen witnesses do so by a clear margin and two only by a relative $4\cdot10^{-15}$, at the level of double-precision rounding of the model data.
All 18 groups are limited by $k^{\min}$ rather than by their nominal values: with every $k_s^{\min}$ halved, 10 remain unrealizable.
These results are insensitive to the $\pm10\%$ default: with $\pm5\%$ or $\pm20\%$, the violated library rules change from 401 to 250 or 640, whereas 18 or 20 groups remain unrealizable, 16 or 18 by a clear margin, and the largest contribution is still the best single removal on 45 of 47 or 47 of 49 multi-source rules.

\paragraph{Shared sources}
In the one library group whose five rules share four sources, greedy by contribution revises each rule on its own and needs $1.10$ times the reduction of Eq.~\eqref{eq:joint}, whose revision renewed propagation confirms for all five rules.
On the other 77 groups with revisions, 75 of them with a single source, and on the modeled systems and AADL rules, greedy coincides with Eq.~\eqref{eq:joint}.
On a fixture with coupled sources (Sec.~\ref{sec:attribute}), removing the largest contributor raises the propagated radius from $0.5$ to $1.5$ against a bound of $0.4$, and Eq.~\eqref{eq:joint} needs a total reduction of $0.2$ where greedy needs $2.2$.
On three fixtures, the revision agrees with renewed propagation in both revisions that satisfy Proposition~\ref{prop:counterfactual} and differs in two of three that do not.

\paragraph{Nonlinear relations}
With the remainder held fixed, Eq.~\eqref{eq:joint} admits a revision for 8 of the 9 library groups with nonlinear rules, but not for the ninth, the nonlinear modeled-system pair, and both CoCoME rules, where the remainder alone exceeds the bound or $k^{\min}$ prevents it. 
The heuristic revisions of Sec.~\ref{sec:attribute} are confirmed by renewed propagation on all 25 nonlinear library rules in groups with revisions, the nonlinear modeled-system pair, and both CoCoME rules.
A branch-and-bound search over $k$ with renewed propagation, stopped within $0.01$ of its lower bound, finds no cheaper revision for the propagated-radius rule of CoCoME, the nonlinear modeled-system pair, and the 8 single-source library groups, $0.6\%$ less for the CoCoME limit, above its certified lower bound of $1.86$, and $3.6\%$ less for one library group, where the remainder model of Sec.~\ref{sec:attribute} is conservative.

\paragraph{Cost}
On the real subjects, analyzing one violated rule from propagation to certified revision takes a median of $0.01\,$s for a library group and $1.3\,$s for a modeled-system rule, and at most $19.2\,$s, almost all of it propagation, whereas Eq.~\eqref{eq:joint} and its certification take less than $0.05\,$s.

\approach decides every violated rule or group of rules, certifies its revisions along affine paths, confirms the nonlinear ones by renewed propagation, needs about half the reduction of reduce-all on the modeled systems and the AADL systems, and comes within $4\%$ of a branch-and-bound search across nonlinear relations.

\subsection{Threats to Validity}
\label{sec:threats}
\approach supports decisions about bounded parameter uncertainty, not about structural or discrete alternatives, and, across nonlinear relations, its enclosures can overapproximate.
Of the 808 values and relation coefficients of the modeled systems, 544 are calibrated rather than cited, and 354 relation coefficients come from linearizations at an operating point, so results are exact for the declared model, not for the physical system.
Revisions measure the numerical effect of reducing sources, not their engineering cost, and cannot shift nominal values.
Except for the AADL requirements, the rules and the injected defects of RQ1 are ours or assigned (Table~\ref{tab:results}).
The library systems are external, but 207 of their 259 source intervals are defaults.
Their bounds are tolerance classes we assigned by quantity type, and each component instance counts as a model, so cross-model attribution there is expected rather than a finding.
We chose the modeled systems' thresholds and model boundaries ourselves, and the AADL examples are tool demonstrations rather than industrial architectures.
Couplings between sources and further determining relations occur only in fixtures, so how often they matter in practice remains open.
Without a study with practicing architects, the evaluation does not establish effects on effort or decision quality.

\section{Related Work}
\label{sec:related_work}

\paragraph{Uncertainty in software architecture}
Uncertainty is a first-class concern of architecting~\cite{garlan2010software}.
Taxonomies classify its sources, locations, and levels~\cite{perez2014uncertainties,walker2003defining,makelburg2026surveying}, software models represent it~\cite{troya2021uncertainty,bertoa2020incorporating}.
Architecture evaluation under uncertainty has been surveyed~\cite{sobhy2021evaluation}, and self-adaptive systems treat it at run time~\cite{esfahani2013uncertainty,mahdavi2017classification}.
Within these taxonomies, \approach addresses bounded parameter uncertainty at design time, not structural or probabilistic uncertainty.
Information value~\cite{letier2014uncertainty,moreno2018uncertainty}, sensitivity points~\cite{kazman2000atam,racu2008sensitivity}, and robust optimization~\cite{meedeniya2012robust} indicate which uncertainty matters, whereas \approach quantifies how much each source contributes to a violated bound and how far it must shrink.
Closest to our setting, Acosta et al.~\cite{acosta2022uncertainty} outline how a consistency-management tool could propagate parameter uncertainty along consistency specifications via hand-supplied functions, without analysis or evaluation.
\approach derives the propagation from the declared relations, preserves source identity, and adds uncertainty requirements, attribution, and revision.

\paragraph{Architectural uncertainty impact}
Architecture-based uncertainty impact analysis~\cite{hahner2023architecture,hahner2025architecture} builds on change impact analysis~\cite{rostami2017architecture} to propagate classified uncertainty sources through an architecture model and locate confidentiality violations~\cite{seifermann2019data}, and UnCertaGator~\cite{hagel2026uncertagator} keeps uncertainty annotations traceable across artifacts.
Both propagate labels and report which sources reach a violation, but not how much each contributes or whether a permitted revision can resolve it. 

\paragraph{Source-preserving propagation and attribution}
Affine arithmetic~\cite{de2004affine} associates each source with a noise symbol whose coefficient is its contribution, as Fluctuat~\cite{goubault2011static} and metrological uncertainty budgets~\cite{jcgm2008evaluation} use to decompose an uncertainty by origin.
Under declared constraints, a coefficient overstates a source's feasible contribution, so we compute contributions by linear programming over the feasible set of a constrained zonotope~\cite{scott2016constrained}.
The joint revision of Eq.~\eqref{eq:joint} dualizes worst-case linear constraints as in robust optimization~\cite{bertsimas2011theory} and relates to its reduction of uncertainty sets~\cite{arslan2024uncertainty}.
Learned response surfaces approximate inconsistency and its repair~\cite{makelburg2026estimating}, whereas \approach certifies per-source revisions.

\section{Conclusion}
\label{sec:conclusion}

\approach lets an architect audit uncertainty requirements, trace violations across models to their source contributions, and hand each team a permitted source revision whose certified optimality gap holds for the declared model along affine paths.
On the AADL systems and a third to a half of the other multi-source rules, the source to revise lies in a model other than the constrained quantity, and fewer sources need revision than reach the violation.
Where no permitted revision suffices, as in 18 library groups, \approach certifies this instead of proposing one.
Future work concerns rules developed with industrial architects, source-specific revision costs, coupled sources in external models, tighter nonlinear enclosures, and vector limits.

\bibliographystyle{IEEEtran}
\bibliography{bibliography}

\end{document}